\documentclass{article}
\usepackage{graphicx}
\usepackage{amsmath}
\usepackage{amsfonts} 
\usepackage{authblk}
\usepackage[most]{tcolorbox}
\usepackage{todonotes}
\usepackage{pdflscape}
\usepackage{pgfplots}
\usepackage{siunitx}
\usepackage[siunitx]{circuitikz}  
\usepackage{adjustbox}
\usepackage{url}
\usepackage{lineno}
\DeclareSIUnit{\townsend}{Td}

\newcommand{\hvalve}[2]{\draw[line width=1pt] (#1-45,#2-25)--(#1+45,#2+25)--(#1+45,#2-25)--(#1-45,#2+25)--cycle;}
\newcommand{\vvalve}[2]{\draw[line width=1pt] (#1-25,#2-45)--(#1+25,#2+45)--(#1-25,#2+45)--(#1+25,#2-45)--cycle;}
\newcommand{\gnd}[3]{\begin{scope}[shift={(#1,#2)},rotate=#3,line width=1pt]
  \draw (0,0)--(-38,0); \draw (-38,-40)--(-38,40);
  \draw (-56,-28)--(-56,28); \draw (-73,-17)--(-73,17);\end{scope}}
\newcommand{\scint}[2]{\begin{scope}[shift={(#1,#2)},line width=1pt]
  \draw (-51,0)--(51,0)--(51,133)--(37,199)--(-37,199)--(-51,133)--cycle;
  \draw[rounded corners=2pt] (-40,199)rectangle(40,318);
  \draw[olive!60!black,line width=0.8pt] (-18,222) arc[start angle=100,end angle=-80,radius=14];
  \draw[olive!60!black,line width=0.8pt] (-18,262) arc[start angle=100,end angle=-80,radius=14];
  \draw[olive!60!black,line width=0.8pt] (12,230) arc[start angle=80,end angle=-100,radius=14];
  \draw[olive!60!black,line width=0.8pt] (12,285) arc[start angle=80,end angle=-100,radius=14];
  \draw (0,318)--(0,356);\end{scope}}

\title{Cluster Densities of High-Energy Muons in CO$_2$, R-134a, and HFO-1234ze(E)}

\author{Dario Stocco*$^{(a)}$, Michele Pulver$^{(a)}$, Tudor Sigmund$^{(a)}$, \\
Luca Quaglia$^{(a,b)}$, and Christian M. Franck$^{(a)}$}
\date{$^{(a)}$ Institute for Power Systems and High Voltage Technology, \\ 
ETH Zurich, 8092 Zurich, Switzerland \\
$^{(b)}$ Università degli Studi di Torino Dipartimento di Fisica, \\
10125 Torino, Italy \\[2ex]
* stoccod@ethz.ch \\[2ex]
Dezember 2026}

\begin{document}

\maketitle

\begin{abstract}
    We present measurements of the cluster density of high-energy muons for CO$_2$, R-134a, and HFO-1234ze(E) based on the 0-counting method. For this, we developed a wire tube with a low-noise, high-sensitivity readout and acquired data at CERN's SPS H4 beam line. Including uncertainties from alignment of the scintillators for ground truth measurement, from counting statistics, and from failing to detect spurious events, the following densities at NTP were calculated from low-pressure measurements: CO$_2$ \SI[separate-uncertainty = true]{54(15)}{\per \centi \meter}; R-134a \SI[separate-uncertainty = true]{106(20)}{\per \centi \meter}; HFO-1234ze(E) \SI[separate-uncertainty = true]{127(18)}{\per \centi \meter}. HEED simulations fall within the uncertainty intervals for CO$_2$ and R-134a, whereas the simulation for HFO-1234ze(E), being \SI{107.1}{\per \centi \meter}, is slightly outside. 
\end{abstract}

\section{Introduction}

Resistive Plate Chambers (RPCs) are gaseous particle detectors used to cover large areas, such as at the Large Hadron Collider (LHC) experiments at CERN, Geneva. For stable operation, RPCs contain a high fraction of the fluorinated greenhouse gases (GHGs) R-134a and SF$_6$ in the gas mixture. Since GHGs accelerate climate change and will be banned in the near future according to the EU F-gas regulation \cite{eu_fgas}, an alternative eco-friendly mixture is being sought \cite{env_cern}. For a few years, research groups have formed, such as the RPC ECOGas@GIF++ collaboration \cite{qua+24}, experimentally investigating novel ultra-low GWP molecules in the mixture to reduce emissions. One of the main results of the collaboration's research is the identification of HFO-1234ze(E) as a good candidate to replace R-134a. In parallel, the effort to numerically model the RPC performance with eco-gases has increased \cite{bia20, datta_thesis, stocco_hfo}. These models rely on characteristic parameters of each molecule in the mixture. For example, the electron swarm parameters describe avalanche formation and, relevant for this work, the primary ionization characterizes the interaction of radiation with the gas mixture, leading to the formation of primary electron-ion pairs. The latter is typically parametrized with the cluster density, i.e. the number of ionizing collisions per unit length, and the cluster size, i.e. the number of electron-ion pairs generated per ionizing collision \cite{sau14}. Having accurate experimental data for these parameters is integral to reproducing RPC performance data with simulations.

There are a few important works that present the measured cluster density in various gases, mostly with electrons and positrons \cite{mcclure, malamud, rieke}. They went further and measured the cluster density as a function of the incident particle's energy to retrieve the associated ionization cross-section. Together, they include data on over 60 different molecules. \cite{mcclure} and \cite{rieke} inferred cluster density by measuring the detector's inefficiency (no cluster deposited inside the detector) as a function of the pressure, known as \textit{0-counting}. For thin detectors (cm-scale), the number of clusters is Poisson-distributed and approximately scales linearly with pressure. On the other hand, \cite{malamud} used a \textit{time-of-flight} detector to separate the signal from each cluster. Each peak in the signal is referred to as a cluster, so the number of clusters was directly counted, and the authors referred to this method as \textit{direct counting}. 
Smirnov \cite{heed} introduced the model HEED to simulate the primary ionization parameters from first principles. The simulation relies on shell-wise photoionization cross-sections, which become challenging for large complex molecules such as R-134a and HFO-1234ze(E) (shorthand HFO). Further, it relies on experimental data for validation purposes. In HEED, complex molecules can be modeled as a superposition of similar smaller molecules. In the high-energy limit, this approximation tends to become sufficient.

For novel eco-friendly molecules such as HFO, experimental data on primary ionization is missing. In fact, experimental data on R-134a is missing as well despite being used in almost all modern RPCs. Therefore, in this paper, we repeat the measurements of \cite{rieke} on CO$_2$ to validate the setup developed in this work, and then extend to R-134a and HFO. Because we could not access a monochromatic electron source in time to resolve the cluster density in energy, we performed the measurements with high-energy muons having a broad energy spectrum at the CERN SPS H4 beam line.

This work is structured as follows. We introduce the necessary theory on primary ionization, followed by a description of the experimental setup. Then we discuss the sources of uncertainty. Finally, we present the results for cluster densities extrapolated to normal temperature and pressure (NTP) and compare the results with HEED and specifically CO$_2$ with literature values.

\section{Methods}

The cluster density describes the average number of electron-ion pair clusters per unit length produced by ionizing radiation. In the case of thin detectors, the energy of the impinging particle from collisions is not changed drastically, and the cluster density along the trajectory is constant.
The number of clusters along a short path length $L$ is hence distributed as $N_{\text{cl}} \sim \operatorname{Poisson}(\langle N_{\text{cl}} \rangle)$,  where $\langle N_{\text{cl}} \rangle$ is the average number of clusters along $L$. The 0-counting method estimates the zero probability of the Poisson distribution, also known as the intrinsic inefficiency of a detector, as

\begin{equation}
    \operatorname{P}(N_{\text{cl}} = 0) 
    = \exp(-\langle N_{\text{cl}} \rangle) 
    \approx \frac{N_0}{N},
\end{equation}

\noindent where $N_0$ is the number of zero events (no observations) out of $N$ observations for a perfectly efficient detector. The average number of clusters is thus obtained as

\begin{equation} \label{eq:cluster_ineff}
    \langle N_{\text{cl}} \rangle = -\ln \operatorname{P}(N_{\text{cl}} = 0) \approx -\ln\frac{N_0}{N}.
\end{equation}

\noindent According to Rieke and Prepjechal \cite{rieke}, the cluster density is proportional to the pressure. Thus, we are interested in the pressure-reduced cluster density

\begin{equation}
    \frac{\langle N_{\text{cl}} \rangle}{pL}  = \text{const.}
\end{equation}
    
\noindent which is assumed constant, despite recent efforts by Smirnov \cite{heed}, who claims that the average cluster density has a pressure dependence. According to calculations of HEED, the pressure dependence can lead to an overestimation of the cluster density inferred from low-pressure measurements. In the case of CO$_2$, the overestimation is around \SI{5}{\percent}. Nevertheless, the cluster density at NTP is obtained by measuring the inefficiency at various pressures and linear regression on $\langle N_{\text{cl}} \rangle / L$. Biases may arise in the linear regression, and the pressure-reduced cluster density is proportional to the slope according to arguments presented by \cite{rieke}.
    
In the framework of this experiment, the generated charge $Q$ of the avalanche resulting from the passage of a muon normal to the detector is measured and compared to the threshold charge for detection. To achieve optimal efficiency and reduce the fraction of missed events, the efficiency curve is measured for each pressure to identify the plateau. The inefficiency is then determined from the efficiency plateau, the region where the efficiency does not change if the applied voltage is increased, and is thus independent of the applied voltage.

\subsection{Experimental Setup and Detector Design}

\begin{figure}
    \includegraphics[width=\textwidth]{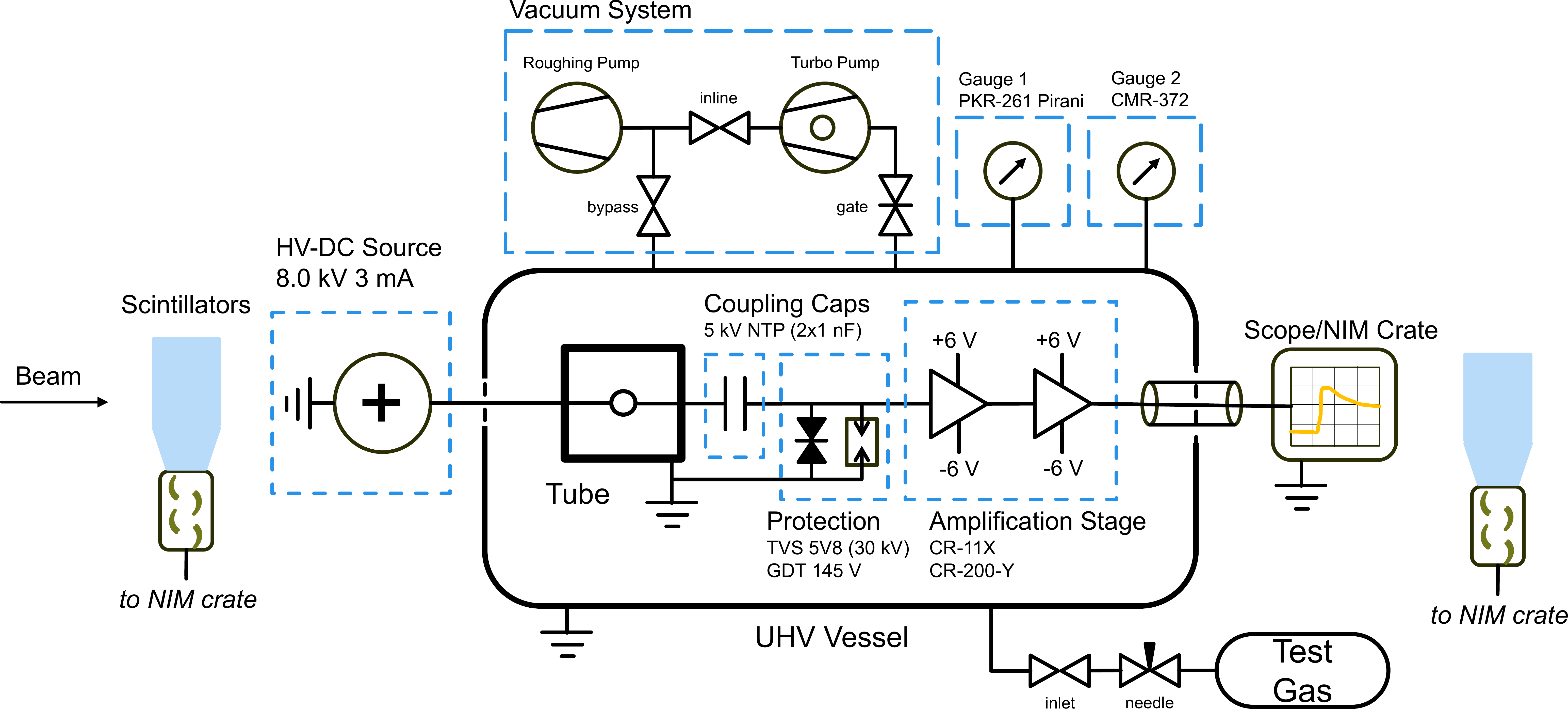}
    \caption{Simplified schematic of the experimental setup with the beam coming from the left. The wire tube inside the UHV vessel is supplied by the HV-DC source (positive polarity). The wire is AC-coupled via two coupling capacitors to the amplification stage, and the signal is recorded by the scope. The amplification stage consists of the charge amplifier (CR-11X) followed by the shaper (CR-200-Y). There are two pressure gauges, a full-range one (PKR-261) measuring from atmospheric pressure down to UHV and one (CMR-372) measuring from \SI{100}{\milli \bar} down to \SI{0.1}{\milli \bar}. A two-stage pump system (vacuum system) brings the setup to UHV and is also used to control the pressure of gases brought into the system via the test-gas bottle. Scintillators aligned with the active area of the wire tube are used as ground truth.}
    \label{fig:setup}
\end{figure}

The experimental setup is illustrated in Figure~\ref{fig:setup} as installed in the GIF++ bunker at the SPS H4 beam line. The beam line delivers a broad energy spectrum of muons up to \SI{150}{GeV}. The main detection component of the setup is a wire tube in a \SI{40}{\liter} ultra-high vacuum (UHV) vessel to control the gas mixture and pressure. The vacuum is pumped with a two-stage system made of a roughing and turbo pump, reaching a base pressure of \SI{1e-8}{\milli \bar}. Two freshly calibrated pressure gauges were installed: a PKR-261 Pirani from Pfeiffer Vacuum to measure the full pressure range and a CMR-372 from Pfeiffer Vacuum to measure the relevant range between \SI{0.1}{\milli \bar} and \SI{100}{\milli \bar} with an uncertainty of \SI{0.15}{\percent} as given by its data sheet. The test gas is flushed into the vessel via two valves (inlet and needle) to reach the desired pressure values. We did not continuously flush the vessel with gas; instead, we flushed it at least twice with fresh gas before changing the pressure or switching gases to reduce uncertainty from contamination. CO$_2$ was supplied by Linde with a purity of \SI{99.995}{\percent}, and R-134a and HFO were supplied by Climalife with a purity of \SI{99.5}{\percent}.
The wire tube bias voltage was supplied from a CAEN N1470 HV-DC source up to \SI{8}{\kilo \volt}, with the wire at positive polarity and the housing grounded. Since the detector is operated at low pressures, the mixture needs to be quenched externally. We did this by adding a \SI{500}{\mega \ohm} resistor to the HV line. The wire was then AC-coupled with two \SI{1}{\nano \farad} high-voltage ceramic capacitors to the charge integration and amplification stage. The charge integrator (charge-sensitive amplifier or CSA) CR-110 was acquired from Cremat and has a gain of \SI{1.4}{\volt \per \pico \coulomb}. Its input was protected by a TVS diode with a breakdown voltage of a few volts, backed up by a gas discharge tube with a breakdown voltage of \SI{145}{\volt}. The CSA was followed by a shaping amplifier, CR-200-500ns from Cremat, with a shaping time of \SI{500}{\nano \second} and additional gain of \SI{10}{}. To reduce noise as much as possible, the voltage source of the amplifiers was filtered by low-dropout regulators (LDOs). An HDO6054 oscilloscope from Teledyne LeCroy with \SI{750}{\mega \hertz} bandwidth recorded and stored each waveform.
For the ground truth measurement, we used five scintillators S$_i$, $i=1,2,3,4,5$. Two were outside the GIF++ bunker, two were in front of the setup upstream of the beam, and one was at the back of the setup downstream of the beam. The oscilloscope was triggered by the coincidence $S_1 \cdot ... \cdot S_5$. We used a dedicated mechanical installation based on lifting tables to align the scintillators with the active area of the wire tube. 

\begin{figure}
    \includegraphics[width=\linewidth]{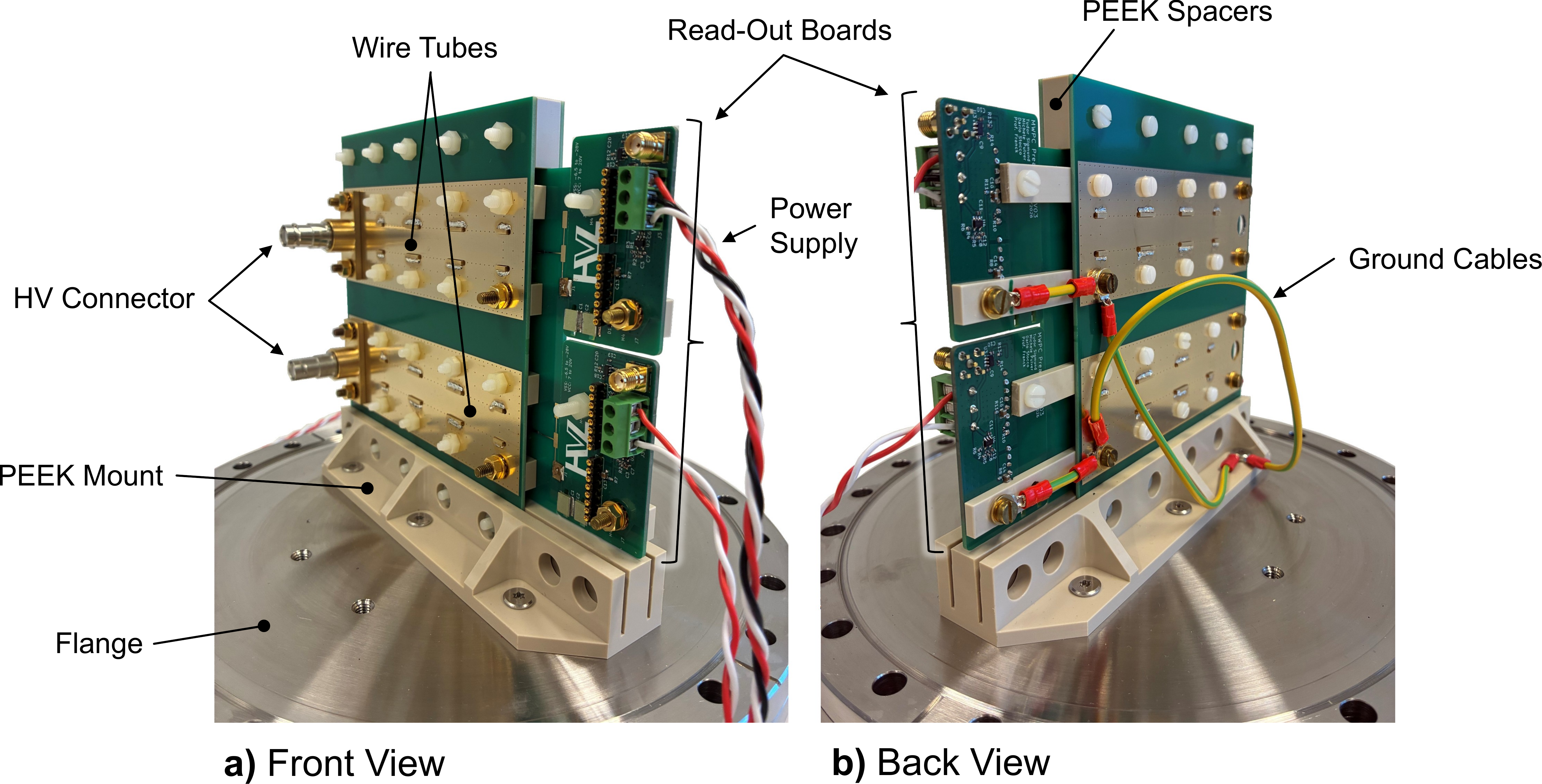}
    \caption{Picture of the detector including two wire tubes mounted onto the flange. In a), the detector is shown from the front, with the two high-voltage connectors at the back, one for each tube. A read-out stage (powered by an external low-voltage bench power supply) is connected to each tube. b) shows the back of the detector and the ground cables grounding each tube with the flange.}
    \label{fig:detector}
\end{figure}

The detector was developed in-house based on printed circuit boards (PCBs), as can be seen in Figure~\ref{fig:detector}. It includes two square wire tubes with a side length of \SI[separate-uncertainty = true]{1.010(5)}{\centi \meter}. The wire is gold-plated tungsten with a diameter of \SI{20}{\micro \meter}, acquired from Goodfellow. The spacers were precisely machined from Polyetheretherketone (PEEK), which maintains stiffness well. To ensure good connections, we gold-plated all contacts. The read-out stages were also produced on four-layer PCBs with internal ground planes to reduce noise and attached to the wire tube construct. The PCB design of the read-out stage can be found here: \url{gitlab.com/ethz_hvl/csa_read_out_board}. A stiff PEEK mount was used to connect the detector to the inside of a vacuum flange. 

\subsection{Data Analysis and Uncertainty Estimation} \label{sec:analysis_uncertainty}

All data, including one waveform for each muon passing through the experimental setup, were post-processed in Python to determine the efficiencies. The waveforms were first low-pass filtered in accordance with the bandwidth of the shaper amplifier. Then, for each waveform, we discarded the event if the amplifier saturated or experienced activity from previous events within a \SI{180}{\micro \second} window. We also discarded events where the signal baseline was outside a predefined window. This ensured we avoided pile-up effects and possibly reduced background noise from the GIF++ Cesium source; we observed no rate effect with the GIF++ Cesium source on, i.e. the degradation of the efficiency plateau, since we were as far from the source as possible. For the non-discarded events, a voltage threshold of \SI{10}{\milli \volt} was used for detection. This threshold corresponds to a charge of $Q_{\text{th}} \approx \SI{0.71}{\femto \coulomb}$.

The intersection of the active area of the ground truth setup with the covered area $A_{\text{GT}}$ may not be fully contained in the active area of the detector $A$, i.e. muons detected by the ground truth may not pass through the active area. The measured charge is then $\Tilde{Q} = bQ$ with $b \sim \operatorname{Bernoulli}(\varepsilon_{\text{GT}})$, where $\varepsilon_{\text{GT}} = (A\cap A_{\text{GT}})/A_{\text{GT}}$ denotes the total efficiency of the detector with respect to the ground truth. That can be incorporated by the effective measured efficiency $\varepsilon_{\text{eff}} := \varepsilon_{\text{meas}} / \varepsilon_{\text{GT}}$. We determined $\varepsilon_{\text{GT}} = \SI[separate-uncertainty = true]{98.4(0.05)}{\percent}$ measuring at elevated pressure.
    
While estimating the inefficiency, the detector might miss events where the total induced charge is less than the threshold charge $Q_{\text{th}}$. The probability of missed charges is approximately given by the probability of the null events and the probability that one cluster was deposited multiplied by the probability that this cluster is too small in charge,

\begin{equation}
    \operatorname{P}(Q < Q_{\text{th}}) \approx P(N_{\text{cl}} = 0) + P(N_{\text{cl}} = 1) P(Q < Q_{\text{th}} | N_{\text{cl}} = 1).
\end{equation}

\noindent Upon calculating $P(N_c = 0)$, the additional one-sided uncertainty $\sigma_{\text{miss}} := P(N_c = 1) P(Q < Q_{\text{th}} | N_c = 1)$ arises contributing to the efficiency as $\varepsilon_{\text{eff}}\,^{+\sigma_{\text{miss}}}_{-0}$. From the measured charge spectrum, we approximate $P(Q <  Q_{\text{th}} | N_{\text{cl}} = 1)$ by fitting an exponential distribution to the charge densities up to a charge of \SI{300}{\femto \coulomb} and infer the missing charge.

The total upper/lower uncertainty on the effective efficiency using classic error propagation and adding the uncertainty from missed events is then given by the sum,

\begin{equation}
    \sigma_{\varepsilon_{\text{eff}}}^2 = \frac{\sigma_{\varepsilon_{\text{meas}}}^2}{\varepsilon_{\text{GT}}^2} + \left(\frac{\varepsilon_{\text{meas}}}{\varepsilon_{\text{GT}}^2}\right)^2 \sigma_{\varepsilon_{\text{GT}}}^2 +  \sigma_{\text{miss}}^2,
\end{equation}

\noindent with the asymmetric Clopper-Pearson interval of binomial distributions $\varepsilon_{\text{meas}}$ \cite{cp34} and the uncertainty $\sigma_{\text{miss}}$ accounting for missed events as discussed above. From that, it follows that the upper/lower uncertainty on $s := \langle N_{\text{cl}} \rangle / L$ is calculated,

\begin{equation} \label{eq:s_interval}
    \sigma_s^2 = \frac{\sigma_{\varepsilon_{\text{eff}}}^2}{(1 - \varepsilon_{\text{eff}})^2 L^2} + \left(\frac{s}{L}\right)^2 \sigma_L^2.
\end{equation}

\noindent Linear regression on the measured averages of $s$ is made by applying Bayes theorem to the joint distribution of each observation modeled with the split normal-normal distribution. This distribution naturally incorporates the asymmetric uncertainty.

\section{Results}

\begin{figure}
    \centering
    \includegraphics[width=0.95\textwidth]{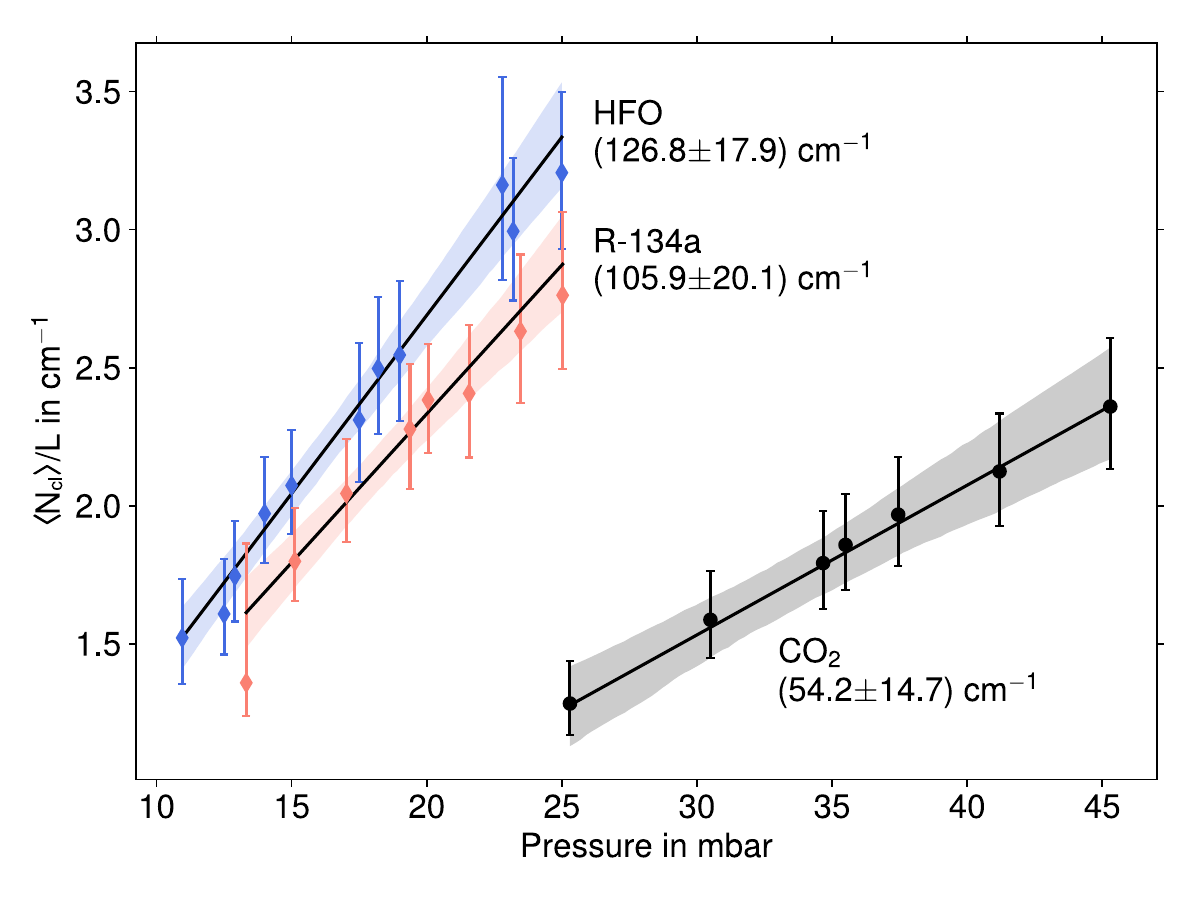}
    \caption{Linear regression for CO$_2$, R-134a, and HFO with asymmetric uncertainty intervals $\sigma_s$ according to equation~(\ref{eq:s_interval}) based on Bayesian inversion. The slope is annotated as extrapolated to NTP, the relevant parameter for most gaseous detector experiments.}
    \label{fig:linreg}
\end{figure}

Figure~\ref{fig:linreg} shows the measured cluster density according to equation~(\ref{eq:cluster_ineff}) as a function of the pressure for CO$_2$ (gray), R-134a (red), and HFO (blue). The error bars on the markers contain the uncertainties discussed in subsection~\ref{sec:analysis_uncertainty}. Linear regression provided the mean and uncertainty at \SI{68}{\percent} confidence level given in the annotated text in the Figure and summarized in Table~\ref{tab:num_cd}, extrapolated to normal temperature and pressure (NTP). For CO$_2$, the cluster density at NTP is \SI[separate-uncertainty = true]{54(15)}{\per \centi \meter}, for R-134a \SI[separate-uncertainty = true]{106(20)}{\per \centi \meter}, and for HFO-1234ze(E) \SI[separate-uncertainty = true]{127(18)}{\per \centi \meter}. Compared to simulations using HEED with \SI{150}{GeV} muons yielding for CO$_2$ \SI{44.8}{\per \centi \meter}, for R-134a \SI{93.6}{\per \centi \meter}, and for HFO \SI{107.1}{\per \centi \meter}. There are no literature values of the cluster density with high-energy muons; nevertheless, we compare it to the cluster density of high-energy electrons in CO$_2$ based on measurements by Rieke and Prepjechal, which is \SI{63.7}{\per \centi \meter}.

\begin{table}
    \centering
    \caption{Cluster density extrapolated to NTP for CO$_2$, R-134a, and HFO. \newline}
    \begin{tabular}{c|ccc}
          & Measurement & HEED (muons) & \cite{rieke} (electrons)\\
         \hline
        CO$_2$ & \SI[separate-uncertainty = true]{54(15)}{\per \centi \meter} & \SI{44.8}{\per \centi \meter} at \SI{150}{GeV} & \SI{63.7}{\per \centi \meter} at \SI{150}{GeV} \\
        R-134a & \SI[separate-uncertainty = true]{106(20)}{\per \centi \meter} & \SI{93.6}{\per \centi \meter} at \SI{150}{GeV} & - \\
        HFO & \SI[separate-uncertainty = true]{127(18)}{\per \centi \meter} & \SI{107.1}{\per \centi \meter} at \SI{150}{GeV} & -
    \end{tabular}

    \label{tab:num_cd}
\end{table}

\section{Discussion}


All three gases show a satisfactory linear dependence with respect to the gas pressure, as expected (see Figure~\ref{fig:linreg}). Comparing the measured values to HEED simulations with \SI{150}{GeV} muons indicates that CO$_2$ and R-134a contain the simulated values within their error bars. However, for HFO, the simulated value is outside the error bar. An important observation is that the simulations produce, in general, lower values than the measured mean for all three gases. Especially for CO$_2$, where the simulation is backed up with experimental data. Considering that the HEED simulations are the true values, the experimental procedure of the 0-counting method with large enough counting statistics will always lead to an overestimation of the cluster density. This is because there will always be missing events with a non-perfect detector, which are hard to recover with post-processing analysis. We further observed that at lower pressure, the quenching properties of the gases are reduced (increasing noise), and in combination with a smaller amplification gain, the probability of missed events increases. Therefore, the measured inefficiency is always higher than the intrinsic one. Additionally, non-linear pressure dependence on the cluster density according to HEED leads to an additional overestimation of the true value when extrapolating to NTP. This means that we actually report an upper bound on the cluster density. In this work, we incorporated the sources of noise conservatively to be certain about the reported experimental data so that the true values are expected to be within the error bars.
Alternatively, one can argue that the implementation of HFO in HEED is a rough approximation, which could explain why it provides such a small cluster density compared to our measurements. In HEED, HFO is implemented as a superposition of the photoabsorption cross-sections of C$_2$H$_6$, H$_2$, and atomic fluorine.

\section{Summary, Conclusion, and Outlook}

In this publication, the cluster density of high-energy muons in CO$_2$, R-134a, and HFO-1234ze(E) is measured. This is the first measurement of the cluster density in R-134a and HFO-1234ze(E). To do so, we built a square-bore wire tube in a vacuum chamber with a low-noise readout stage, including a charge-sensitive amplifier and a shaper amplifier. The setup was placed in the GIF++ bunker at the SPS H4 beam line, as far as possible from the Cesium source. Analysis showed that the Cesium source does not disturb our measurements, as the efficiency plateau did not change with the source on. Including statistical and systematic uncertainties conservatively allows us to reproduce HEED simulations for CO$_2$ (\SI[separate-uncertainty = true]{54(15)}{\per \centi \meter}) and R-134a (\SI[separate-uncertainty = true]{106(20)}{\per \centi \meter}) within the reported uncertainties. For HFO (\SI[separate-uncertainty = true]{127(18)}{\per \centi \meter}), the HEED simulation is slightly outside the reported uncertainties. Our best hypothesis is that the implementation of HFO in HEED is a rough approximation and needs to be adjusted to produce higher cluster densities. In principle, the same argument holds for R-134a. However, given the uncertainty in our setup, we cannot conclude the same.
Therefore, to support our hypothesis, it would be beneficial to reduce the uncertainties in the experimental setup. That can be done by increasing the detection area to get $\varepsilon_{\text{GT}} = \SI{100}{\percent}$ and by measuring monochromatic particles (possibly electrons) to infer the total ionization cross-section as a function of energy, similar to Rieke and Prepjechal.

\section*{Acknowledgment}
The project has been funded by the Swiss National Science Foundation (SNSF) under Grant No. 212060 for the project entitled \textit{Environmental Friendly Gas Mixtures for Gaseous Tracking and Timing Detectors}.
We are very grateful to Fabian Mächler for supporting us in building the experimental setup and to Martin Klöckner for helping us with the vacuum system. We thank Paolo Martinengo for giving us a free slot at the GIF++ facility and Giuseppe Pezullo for the great support during the beam tests. Finally, we sincerely thank Paolo Crivelli and his group for trusting us as team members to operate at CERN.

\end{document}